\documentclass[aps,pre,twocolumn,superscriptaddress,10pt]{revtex4-2}

\usepackage{amsmath,amssymb}
\usepackage{graphicx}
\usepackage{bm}
\usepackage{hyperref}
\usepackage{orcidlink}

\begin{document}

\title{Self-trapping and guaranteed charge of a one-axis-twisting quantum battery under an uncertain drive}

\author{M. Y. Abd-Rabbou\,\orcidlink{0000-0003-3197-4724}}
\email{m.elmalky@azhar.edu.eg}
\affiliation{School of Physics, University of Chinese Academy of Sciences, Yuquan Road 19A, Beijing 100049, China}
\affiliation{Mathematics Department, Faculty of Science, Al-Azhar University, Nassr City 11884, Cairo, Egypt}
\author{A.-S. F. Obada\,\orcidlink{0000-0001-5862-7365}}
\affiliation{Mathematics Department, Faculty of Science, Al-Azhar University, Nassr City 11884, Cairo, Egypt}
\author{Cong-Feng Qiao\,\orcidlink{0000-0002-9174-7307}}
\email{qiaocf@ucas.ac.cn}
\affiliation{School of Physics, University of Chinese Academy of Sciences, Yuquan Road 19A, Beijing 100049, China}
\affiliation{International Centre for Theoretical Physics Asia-Pacific, UCAS, Beijing 100190, China}

\begin{abstract}
We study the charging of a quantum battery of many two-level systems with a one-axis-twisting interaction. A resonant drive charges the battery, and its amplitude can change in time within a known band. The interaction alone cannot change the number of excitations, and the collective spin has a bounded length. Together these give an upper limit on the charge for any number of two-level systems, also with collective decay. For a large battery the collective spin precesses about the drive and a self-field set by the charge. Below half charge the self-field turns the spin towards the drive axis, and a drive weaker than a threshold leaves the battery self-trapped. Bounding the angular speed of the spin from both sides, we obtain lower and upper limits on the charge as functions of time up to half charge, attained by the weakest and the strongest constant drives. Above half charge the self-field reverses. Away from the threshold a numerical optimisation over a range of bands shows that the constant drives remain the fastest and the slowest drives up to a guaranteed charge. Every drive in the band reaches or approaches this charge, and a drive that switches once reaches no more. We obtain the guaranteed charge in closed form. For narrow bands it jumps at the threshold, a consequence of the transition between Josephson and Rabi dynamics. Exact dynamics of finite batteries approaches the results for a large battery, and near the threshold it smooths the jump. Collective decay raises the self-trapping threshold, and above it the decaying constant drives remain the fastest and the slowest drives below half charge. With decay the state is mixed, and in finite batteries the largest ergotropy falls together with the largest charge.
\end{abstract}

\maketitle

\section{Introduction}
\label{sec:intro}

A quantum battery is a quantum system that stores energy and delivers it as work~\cite{AlickiFannes2013,Campaioli2024,Ferraro2026}. The largest work that a cyclic unitary operation can extract from a state is its ergotropy~\cite{Allahverdyan2004}. Collective charging of many identical cells can raise the charging power above that of independent cells~\cite{Binder2015,Campaioli2017,Ferraro2018}.

How fast a quantum system can evolve is bounded by quantum speed limits~\cite{MandelstamTamm1945,MargolusLevitin1998,Deffner2017}. Speed limits have been formulated for open systems~\cite{Taddei2013,delCampo2013}, for the expectation values of observables~\cite{GarciaPintos2022} and for macroscopic transitions~\cite{Hamazaki2022}. For quantum batteries they give a lower limit on the charging time and an upper limit on the charging power~\cite{Campaioli2017,GarciaPintos2020,JuliaFarre2020,Gyhm2022,Gyhm2024}. Optimal control finds drives that charge a battery fast or store a large amount of work in it~\cite{Mazzoncini2023}. A lower limit on the charging time tells how fast a target charge can be reached. When the drive is not known in detail, an upper limit on the charging time matters as well. It gives a time by which every possible drive has reached the target. Reverse speed limits give an upper limit on the evolution time and a lower limit on the discharging power of a battery~\cite{MohanPati2021}. Upper limits on the charging time have received less attention than lower limits.

In an experiment the amplitude of a drive is known within a tolerance. It may drift, fluctuate or deviate from its calibrated value. Robust control addresses such uncertainty with composite pulses~\cite{Levitt1986} and with drives designed for inhomogeneous ensembles~\cite{LiKhaneja2006}. For quantum batteries, charging protocols have been tested against driving errors~\cite{Qi2025}, against systematic errors of a mediating mode~\cite{Qi2021} and against stochastic noise~\cite{Grazi2025}. Uncertainty in the initial state restricts charging as well. Every unitary protocol that raises the energy of some initial states of a closed finite-dimensional battery lowers it for others~\cite{SatheCaravelli2025}.

Interactions between the cells change the charging dynamics. They have been studied in spin chains~\cite{Le2018,Shukla2026} and in batteries of Sachdev-Ye-Kitaev type~\cite{Rossini2020}. Dicke batteries with interacting atoms~\cite{Dou2022,Zhang2023,ZhangMa2024,Yan2026} and the Lipkin-Meshkov-Glick model~\cite{Lipkin1965,Abah2022,Wang2026} have been considered as well, as have two-level systems coupled through a topological waveguide~\cite{Lu2025}. In a Dicke battery the interaction can lower dynamical barriers and guide the charging along faster paths~\cite{Yan2026}. A common all-to-all interaction between two-level systems is the one-axis-twisting interaction~\cite{KitagawaUeda1993}. It has been realised in two-component Bose-Einstein condensates~\cite{Gross2010,Riedel2010} and in atomic ensembles inside an optical cavity~\cite{Leroux2010}, and it has become a standard tool of quantum metrology with atomic ensembles~\cite{Pezze2018}. A collective spin with this interaction and a transverse field is equivalent to a bosonic Josephson junction~\cite{Milburn1997}. In such a junction a strong interaction blocks the transfer of atoms between the two modes when the initial population imbalance is large. The empty battery corresponds to full initial imbalance. This macroscopic self-trapping was predicted~\cite{Smerzi1997,Milburn1997,Raghavan1999} and observed~\cite{Albiez2005,Zibold2010}.

Without interaction between the cells, the charge depends on the area under the amplitude alone. The fastest and the slowest charging then follow from the largest and the smallest amplitude. With interaction the order in which the amplitude takes its values matters, and self-trapping restricts the charge that a weak drive can store. It is then not clear what the fastest and the slowest charging under an uncertain drive are, or up to which charge an upper limit on the charging time exists.

In this paper we derive two-sided speed limits for a battery of many two-level systems with a one-axis-twisting interaction. A resonant drive charges the battery, and its amplitude is known to lie within a band. We identify how the interaction slows the charging and derive lower and upper limits on the charge as functions of time. We also determine up to which charge an upper limit on the charging time exists. We then ask how the limits change for a finite number of two-level systems and in the presence of collective decay.

The paper is organised as follows. Section~\ref{sec:model} introduces the model, defines the speed limits and derives the Rabi limit, an upper limit on the charge that holds for any number of two-level systems. Section~\ref{sec:mf} solves the mean-field dynamics under a constant drive. Section~\ref{sec:limits} derives the two-sided speed limits for a drive that changes within the band below half charge, extends them above half charge by a numerical optimisation, and derives the charge above which no upper limit on the charging time exists. Section~\ref{sec:finite} compares these results with exact dynamics of finite batteries and adds collective decay. Section~\ref{sec:conclusion} summarises the results.

\section{Model and the Rabi limit}
\label{sec:model}

This section introduces the battery, the drive and the charge. It then defines the two-sided speed limits and derives an upper limit on the charge for any number of two-level systems.

We consider $N$ two-level systems with transition frequency $\omega_0$ and collective spin operators $\hat J_\alpha=\frac12\sum_{l=1}^{N}\hat\sigma_\alpha^{(l)}$, $\alpha\in\{x,y,z\}$, where $\hat\sigma_\alpha^{(l)}$ are the Pauli matrices of system $l$. The battery Hamiltonian contains the one-axis-twisting interaction~\cite{KitagawaUeda1993} ($\hbar=1$),
\begin{equation}
\hat H_0=\omega_0\hat J_z+\frac{\chi}{N}\hat J_z^{2},
\label{eq:H0}
\end{equation}
where the factor $1/N$ keeps the energy extensive, since the eigenvalues of $\hat J_z$ are at most $N/2$ in magnitude. For $|\chi|<\omega_0$ the energies $\omega_0m+\chi m^2/N$ of the Dicke states $|J,m\rangle$, with $J=N/2$ and $\hat J_z|J,m\rangle=m|J,m\rangle$, increase with $m$. The empty state $|J,-J\rangle$ is then the ground state, and the full state $|J,J\rangle$ has the highest energy.

A resonant field with circular polarisation and a fixed phase adds the term $\Omega(t)(\hat J_x\cos\omega_0t+\hat J_y\sin\omega_0t)$. Its amplitude $\Omega(t)\ge0$ is the Rabi frequency of a single two-level system. The field rotates together with the spins, so a change of frame removes its time dependence without a rotating-wave approximation. With $|\psi\rangle=\exp(-i\omega_0t\hat J_z)|\tilde\psi\rangle$ the term $\omega_0\hat J_z$ cancels, $\hat J_z^2$ is unchanged and the drive term turns into $\Omega(t)\hat J_x$, so that
\begin{equation}
\hat H(t)=\frac{\chi}{N}\hat J_z^{2}+\Omega(t)\hat J_x .
\label{eq:H}
\end{equation}
The populations of the states $|J,m\rangle$ are the same in both frames, and $\hat H(t)$ keeps the state in the symmetric sector. Complex conjugation in the basis $|J,m\rangle$ followed by a rotation by $\pi$ about the $z$ axis reverses $\hat J_x$, keeps $\hat J_y$ and $\hat J_z$, and reverses the sign of $i$. This antiunitary map sends $\hat H(t)$ to $-\hat H(t)$ with $\chi$ replaced by $-\chi$. It leaves the empty state $|J,-J\rangle$ unchanged up to a phase, so from this state the evolution for $\chi$ and for $-\chi$ gives the same populations. We take $\chi>0$.

The amplitude is not known as a function of time. It stays within a known band, $\Omega_{\min}\le\Omega(t)\le\Omega_{\max}$, and we write $r=\Omega_{\max}/\Omega_{\min}$. Every measurable function of time with values in this band is an admissible drive, and we make no statistical assumption about it. The drive stays resonant with a fixed phase, and its amplitude is the only control.

We measure the charge by the fraction of excited two-level systems, $q=(\langle\hat J_z\rangle+J)/N$. After the drive is switched off, $\hat H_0$ is the Hamiltonian of the battery, and the stored work is the ergotropy with respect to $\hat H_0$. Unitary dynamics keeps the state pure, and the ergotropy of a pure state is its energy above the ground state~\cite{Allahverdyan2004}. With the ground-state energy $-\omega_0J+\chi J^2/N$, the ergotropy per two-level system in units of $\omega_0$ is
\begin{equation}
\varepsilon=q+\frac{\chi}{\omega_0}\,q(q-1)+\frac{\chi}{\omega_0}\,\frac{\mathrm{Var}(\hat J_z)}{N^2}.
\label{eq:erg}
\end{equation}
For a spin coherent state the variance is of order $N$. Linearised fluctuations keep it of this order at any fixed time as the state evolves. Over times that grow with $N$ it can become larger, so for a large battery we always take $N\to\infty$ at fixed time. In a large battery the stored work is then a function of $q$ alone, and it increases with $q$ for $\chi<\omega_0$.

For a target charge $\bar q$ the charging time $\tau^*(\bar q)$ is the first time at which $q(t)\ge\bar q$. A two-sided speed limit for the band consists of a lower and an upper limit on $\tau^*(\bar q)$ that hold for every admissible drive. Inverted, they give an upper limit on the charge $q(t)$ and a lower limit on the largest charge reached so far, $Q(t)=\max_{t'\le t}q(t')$. A limit is tight when an admissible drive attains it. The drive is unknown, so a drive switched off at a preset time does not secure the target. Securing it requires monitoring of the charge, as in measurement-based and feedback charging~\cite{Gherardini2020,Mitchison2021}. A weak measurement of the charge with an uncertainty well above $N^{-1/2}$ adds a phase spread smaller than that of a spin coherent state, so it does not change the dynamics of a large battery at leading order. Once the drive is off, the interaction keeps the charge constant.

We now derive the upper limit on the charge from the Heisenberg equations and the length of the collective spin.

With $[\hat J_x,\hat J_y]=i\hat J_z$ and its cyclic permutations, the Hamiltonian~(\ref{eq:H}) gives
\begin{align}
\frac{d\langle\hat J_x\rangle}{dt}&=-\frac{\chi}{N}\langle\hat J_y\hat J_z+\hat J_z\hat J_y\rangle,\nonumber\\
\frac{d\langle\hat J_y\rangle}{dt}&=\frac{\chi}{N}\langle\hat J_x\hat J_z+\hat J_z\hat J_x\rangle-\Omega\langle\hat J_z\rangle,\label{eq:heisenberg}\\
\frac{d\langle\hat J_z\rangle}{dt}&=\Omega\langle\hat J_y\rangle.\nonumber
\end{align}
The interaction commutes with $\hat J_z$ and cannot change the charge by itself. It rotates the transverse spin about the $z$ axis by an angle that grows with $\hat J_z$. The drive rotates the spin about the $x$ axis, and the charge grows at the rate set by $\langle\hat J_y\rangle$, the transverse component normal to the drive axis.

The mean spin vector has length at most $J$, since its length is the mean of the spin component along its own direction, and every spin component has eigenvalues between $-J$ and $J$. We define an angle $\theta\in[0,\pi]$ for every state by $q=\sin^2(\theta/2)$, so that $\langle\hat J_z\rangle=-J\cos\theta$. The transverse part of the mean spin then has length at most $J\sin\theta$, and $|\langle\hat J_y\rangle|\le J\sin\theta$. The equation for the charge then reads
\begin{equation}
J\sin\theta\,\dot\theta=\Omega\langle\hat J_y\rangle\le\Omega J\sin\theta ,
\label{eq:rate}
\end{equation}
so that $\dot\theta\le\Omega(t)\le\Omega_{\max}$ wherever $0<\theta<\pi$. Let $t_0$ be the last time before $t$ at which $\theta$ vanishes. After $t_0$ the angle grows at most at the rate $\Omega_{\max}$ and stays below $\pi$ for $t-t_0<\pi/\Omega_{\max}$. Integration from $t_0$ to $t$ gives $\theta(t)\le\Omega_{\max}(t-t_0)\le\Omega_{\max}t$, and hence
\begin{equation}
q(t)\le\sin^2\!\Big(\frac{\Omega_{\max}t}{2}\Big),\qquad \tau^*(\bar q)\ge\frac{\bar\theta}{\Omega_{\max}},
\label{eq:exact}
\end{equation}
for $t\le\pi/\Omega_{\max}$, with the target angle $\bar\theta=2\arcsin\bar q^{1/2}$. This limit holds for any $N$, any interaction strength and any admissible drive. We call it the Rabi limit, since with the interaction the battery charges no faster than independent two-level systems in a Rabi rotation at the largest amplitude. The argument uses no property of the interaction other than its commutation with $\hat J_z$, so the Rabi limit holds for any such interaction, and for mixed states as well.

For $\chi=0$ every two-level system rotates about the $x$ axis by the angle $\int_0^t\Omega(t')\,dt'$, which equals $\theta$ while it stays below $\pi$. The charging time then lies between $\bar\theta/\Omega_{\max}$ and $\bar\theta/\Omega_{\min}$, and the constant drives at the two edges of the band attain these values. The order in which the amplitude takes its values plays no role. With interaction, a lower bound on the charging rate needs a lower bound on $\langle\hat J_y\rangle$. The interaction turns $\langle\hat J_y\rangle$ into $\langle\hat J_x\rangle$ and back, and the transverse spin along the drive axis does not charge the battery. A lower limit on the charge then requires the dynamics of all three components.

\section{Mean-field dynamics and self-trapping}
\label{sec:mf}

\begin{figure*}[t]
\centering
\includegraphics[width=\textwidth]{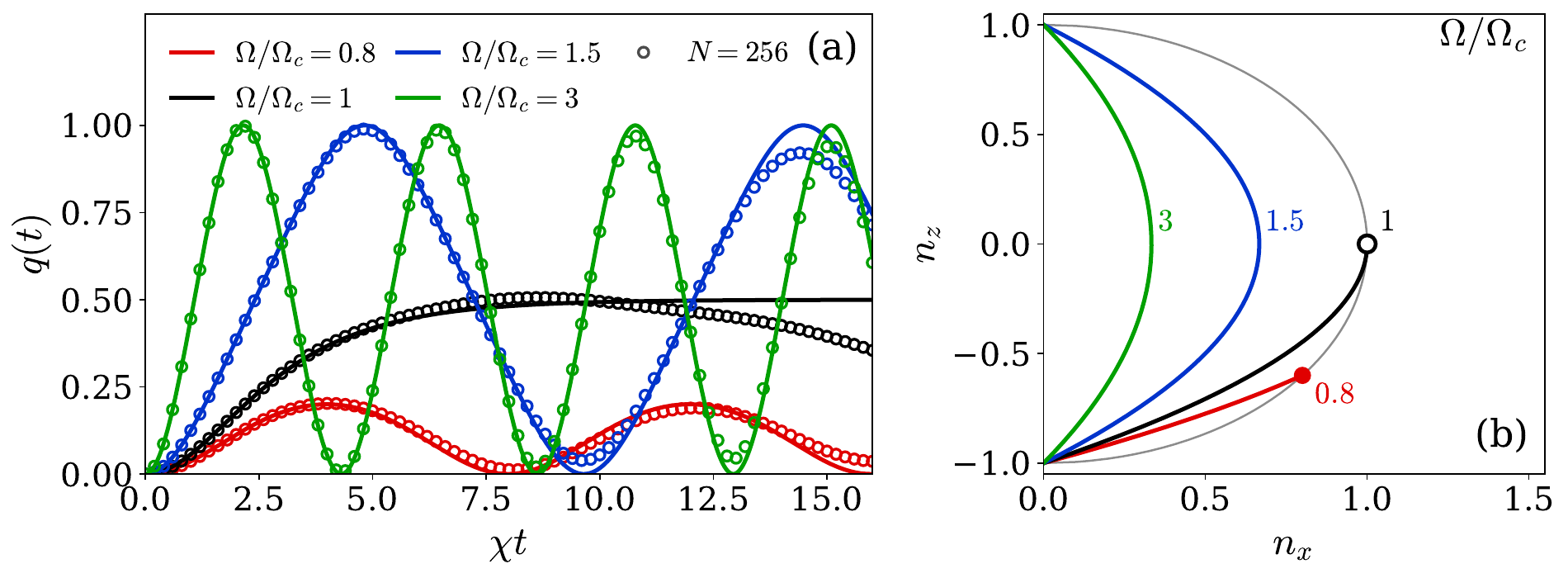}
\caption{Charging under a constant drive. (a) Charge against time for $\Omega/\Omega_c=0.8$, $1$, $1.5$ and $3$. Lines show the mean-field solution and circles exact dynamics for $N=256$. (b) Mean-field trajectories projected on the $(n_x,n_z)$ plane, labelled by $\Omega/\Omega_c$. The grey semicircle marks the states with $n_y=0$. For $\Omega=0.8\,\Omega_c$ the trajectory turns at the dot, where $q=q_{\rm tr}$, and for $\Omega=\Omega_c$ it approaches the fixed point $\mathbf n=(1,0,0)$ (open circle).}
\label{fig:dynamics}
\end{figure*}

This section closes the Heisenberg equations on the mean spin of a large battery. It gives the closed equations a geometric form and solves them for a constant drive.

Each symmetrised product in Eqs.~(\ref{eq:heisenberg}) splits into a product of means and a covariance, for example $\langle\hat J_y\hat J_z+\hat J_z\hat J_y\rangle=2\langle\hat J_y\rangle\langle\hat J_z\rangle+2C_{yz}$, where $C_{yz}$ is the symmetrised covariance of $\hat J_y$ and $\hat J_z$. The empty battery is a spin coherent state with covariances of order $J$, while the products of means are of order $J^2$. As for the variance of $\hat J_z$, they stay of this order at fixed time. In the equations for the normalised spin $\mathbf n=\langle\hat{\mathbf J}\rangle/J$ they then give terms of order $\chi/N$, against terms of order $\chi$ from the products of means. For $N\to\infty$ at fixed time the spin obeys
\begin{equation}
\dot{\mathbf n}=\mathbf B\times\mathbf n,\qquad \mathbf B=(\Omega,0,\chi n_z),
\label{eq:mf}
\end{equation}
with $\mathbf n(0)=(0,0,-1)$ and $|\mathbf n|=1$. The spin precesses about an effective field that combines the drive along $x$ with a self-field $\chi n_z$ along $z$ set by the charge. The charge $q=(1+n_z)/2$ grows at the rate $\dot q=\Omega n_y/2$. Below the equator the self-field points down and turns $n_y$ into $n_x$, towards the drive axis, where the drive cannot raise the spin. Above the equator it points up and turns the spin away from the drive axis. The self-field is the interaction shift $\chi(2m+1)/N\simeq\chi n_z$ of the frequency of the transition from $|J,m\rangle$ to $|J,m+1\rangle$, so the drive is resonant at half charge.

For a constant drive the mean-field energy
\begin{equation}
h=\frac{\chi}{2}\,n_z^2+\Omega n_x
\label{eq:h}
\end{equation}
is conserved. It equals $2\langle\hat H\rangle/N$ for $N\to\infty$, and the empty battery has $h=\chi/2$. A drive detuned by $\delta$ from $\omega_0$ adds the term $\delta n_z$ to $h$. The empty and the full battery then differ in $h$ by $2\delta$, so full charge under a constant drive requires resonance. As the spin rises towards the equator, the interaction energy $\chi n_z^2/2$ falls and the drive energy $\Omega n_x$ takes it up. Conservation of $h$ gives the orbit
\begin{equation}
n_x=k\sin^2\theta,\qquad k=\frac{\Omega_c}{\Omega},\qquad \Omega_c=\frac{\chi}{2},
\label{eq:orbit}
\end{equation}
where the angle $\theta$ of Sec.~\ref{sec:model} is the polar angle of $\mathbf n$ from the south pole, since $n_z=-\cos\theta$. At the equator the orbit requires $n_x=k$. For $\Omega<\Omega_c$ this exceeds one, so the spin turns back before half charge. At $\Omega=\Omega_c$ the orbit meets the equator at the point $(1,0,0)$, and for $\Omega>\Omega_c$ the spin crosses the equator. This is the self-trapping of a bosonic Josephson junction, with the charge in the role of the population imbalance~\cite{Smerzi1997,Raghavan1999}. We call $\Omega_c$ the self-trapping threshold. The threshold refers to a resonant drive whose amplitude is the only control. A detuning $\delta(t)$ that changes in time adds $\delta$ to the $z$ component of $\mathbf B$ in Eq.~(\ref{eq:mf}). A detuning that follows the charge, $\delta=-\chi n_z$, cancels the self-field. The spin then rotates about the $x$ axis as without interaction and reaches full charge for every amplitude. Self-trapping is thus a limit of amplitude control at a fixed frequency, and not of the battery itself.

The transverse spin has length $\sin\theta$ and makes the angle $\varphi$ with the $y$ axis. Since $\dot n_z=\sin\theta\,\dot\theta=\Omega n_y$, the drive raises the spin at the angular speed
\begin{equation}
\dot\theta=\Omega\cos\varphi,\qquad \sin\varphi=\frac{n_x}{\sin\theta}.
\label{eq:speedphi}
\end{equation}
On the orbit $\sin\varphi=k\sin\theta$, and
\begin{equation}
\dot\theta=\Omega\,(1-k^2\sin^2\theta)^{1/2}.
\label{eq:thetadot}
\end{equation}
Separating the variables gives $\Omega t=F(\theta,k)$, where $F(\theta,k)=\int_0^\theta(1-k^2\sin^2\psi)^{-1/2}d\psi$ is the incomplete elliptic integral of the first kind~\cite{DLMF}. Its inverse is the Jacobi amplitude $\mathrm{am}$, and with $\mathrm{cn}=\cos\mathrm{am}$~\cite{DLMF} the charge is
\begin{equation}
q(t)=\frac12\big[1-\mathrm{cn}(\Omega t,k)\big].
\label{eq:qconst}
\end{equation}
With $\mathrm{sn}=\sin\mathrm{am}$ and $\mathrm{dn}$ the derivative of $\mathrm{am}$, which equals $(1-k^2\mathrm{sn}^2)^{1/2}$ for $k<1$, the full trajectory is
\begin{equation}
\mathbf n(t)=\big(k\,\mathrm{sn}^2,\ \mathrm{sn}\,\mathrm{dn},\ -\mathrm{cn}\big),
\label{eq:traj}
\end{equation}
with all functions taken at the argument $\Omega t$ and the modulus $k$. The derivatives $\mathrm{sn}'=\mathrm{cn}\,\mathrm{dn}$, $\mathrm{cn}'=-\mathrm{sn}\,\mathrm{dn}$ and $\mathrm{dn}'=-k^2\mathrm{sn}\,\mathrm{cn}$ show that it solves Eqs.~(\ref{eq:mf}). For $k>1$ the reciprocal-modulus relations~\cite{DLMF}, such as $\mathrm{cn}(u,k)=\mathrm{dn}(ku,1/k)$, express the Jacobi functions through those with modulus $1/k$, and Eq.~(\ref{eq:traj}) then holds at all times.

Above the threshold, $\Omega>\Omega_c$, the battery reaches full charge at $t=2K(k)/\Omega$, with $K(k)=F(\pi/2,k)$, and returns to the empty state at twice this time. Below the threshold the charge $q=[1-\mathrm{dn}(k\Omega t,1/k)]/2$ has the period $2K(1/k)/(k\Omega)$. It turns where $n_y=0$, that is at $\theta=0$ and at $\sin\theta=1/k$, so it oscillates between zero and the trapped charge
\begin{equation}
q_{\rm tr}(\Omega)=\frac12\Big[1-\Big(1-\frac{\Omega^2}{\Omega_c^2}\Big)^{1/2}\Big]<\frac12 .
\label{eq:qtr}
\end{equation}
These solutions are those of the bosonic Josephson junction with full initial population imbalance~\cite{Smerzi1997,Raghavan1999}. At the threshold $q=[1-\mathrm{sech}(\Omega_ct)]/2$, and the spin approaches the point $\mathbf n=(1,0,0)$, where it lies along the drive and the self-field vanishes. This point is a fixed point for every amplitude. With $\ddot n_z=\Omega(\chi n_x-\Omega)n_z$ from Eqs.~(\ref{eq:mf}) and $n_x=1$ to first order, linearising about it gives
\begin{equation}
\ddot n_z=\Omega(\chi-\Omega)\,n_z ,
\label{eq:lin}
\end{equation}
so the point is unstable for $\Omega<\chi$ and stable for $\Omega>\chi$. This is the transition between Josephson and Rabi dynamics of the junction~\cite{Zibold2010}. In the language of the junction, $\chi/\Omega$ is the interaction parameter. Self-trapping of the empty battery sets in where it exceeds two, and the stability of the fixed point changes where it equals one. The first threshold is a property of the orbit that starts at the empty state, and the second a local property of the fixed point.

The time to half charge, $t_{1/2}=K(k)/\Omega$, measures the slowing,
\begin{equation}
\Omega\,t_{1/2}\simeq
\begin{cases}
\dfrac{\pi}{2}\Big(1+\dfrac{k^2}{4}\Big), & k\ll1,\\[3mm]
\ln\dfrac{4}{(1-k^2)^{1/2}}, & k\to1 .
\end{cases}
\label{eq:thalf}
\end{equation}
For weak interaction the delay is of second order in $\chi/\Omega$. Near the threshold the time to half charge diverges as a logarithm, since the trajectory passes close to the unstable fixed point, where the spin moves slowest. Above the threshold the mean power up to full charge, $N\omega_0\Omega/[2K(k)]$, is the fraction $\pi/[2K(k)]$ of the power without interaction.

Figure~\ref{fig:dynamics}(a) shows the charge below, at and above the threshold, and Fig.~\ref{fig:dynamics}(b) shows the trajectories. Exact dynamics for $N=256$ follows the mean-field solution up to the first maximum of the charge. At later times, quantum fluctuations spread the state along the orbit. The spread is largest at the threshold, where the trajectory runs into the unstable fixed point and the mean-field description holds up to times of order $\ln N$~\cite{VardiAnglin2001}.

\section{Two-sided speed limits and the guaranteed charge}
\label{sec:limits}

\begin{figure*}[t]
\centering
\includegraphics[width=\textwidth]{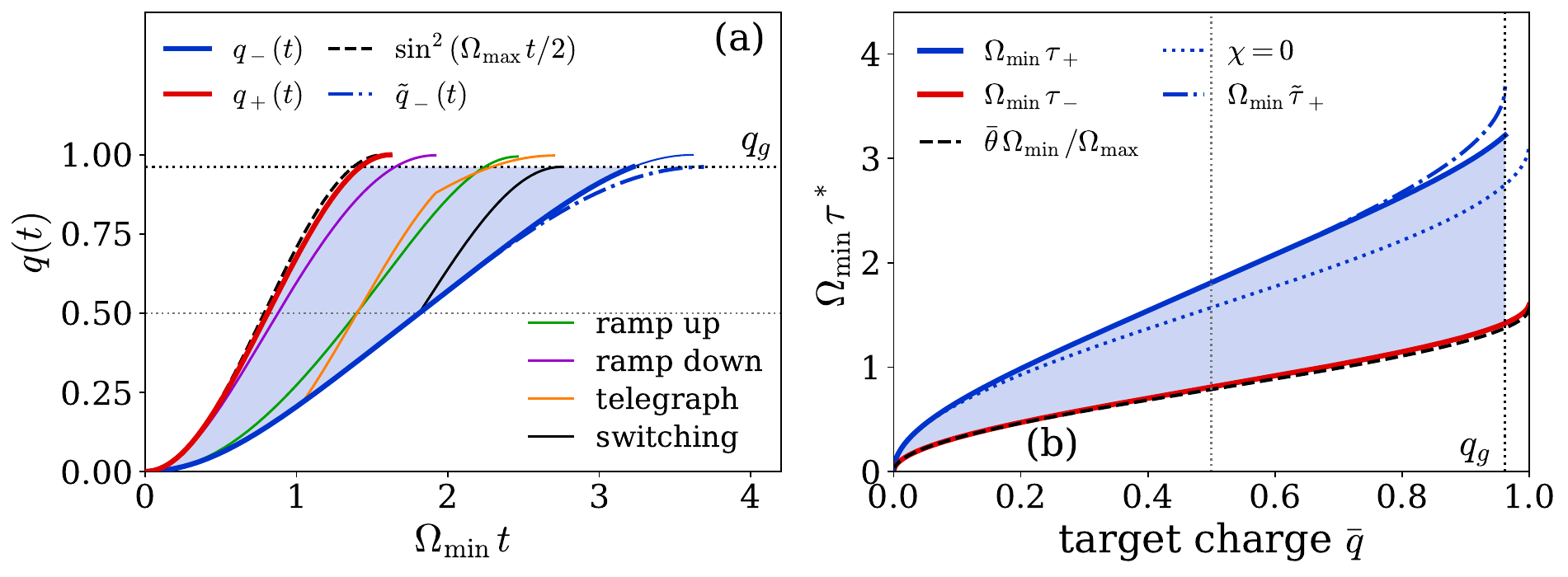}
\caption{Two-sided speed limits for $\Omega_{\min}=1.5\,\Omega_c$ and $\Omega_{\max}=3\,\Omega_c$, with time in units of $1/\Omega_{\min}$. (a) Charge against time. The black dotted line marks $q_g$, and the grey dotted line marks half charge. Thick lines show the limit $q_-(t)$ up to $q_g$ and the limit $q_+(t)$ up to full charge. The thin line continues the curve of the constant drive at $\Omega_{\min}$, and the shaded region lies between the two limits. The dashed line shows the Rabi limit, and the dash-dotted line the analytic slow limit $\tilde q_-(t)$ above half charge. Green and purple lines show a linear ramp from $\Omega_{\min}$ to $\Omega_{\max}$ over $0\le\Omega_{\min}t\le3$ and the reverse ramp. Orange and black lines show a random telegraph signal between the two edges with mean dwell time $1.2/\Omega_{\min}$ and a drive that switches from $\Omega_{\min}$ to $\Omega_{\max}$ at half charge. All four drives are shown up to their first maximum of the charge. (b) Charging-time window against the target, with the same line styles. The dotted blue line shows the slow limit $\bar\theta/\Omega_{\min}$ for $\chi=0$.}
\label{fig:limits}
\end{figure*}

We now let the amplitude change in time within the band. This section bounds the motion of the spin from both sides, first below and then above the equator. It then asks up to which charge every drive in the band arrives.

\subsection{Limits up to half charge}
\label{sec:below}

Below the equator we bound the angular speed of the spin from both sides and integrate these bounds.

While the charge rises, $n_y>0$ and the height $n_z$ can serve as the variable along the trajectory. Dividing the equation for $n_x$ by that for $n_z$ gives
\begin{equation}
\frac{dn_x}{dn_z}=-2k(t)\,n_z,\qquad k(t)=\frac{\Omega_c}{\Omega(t)}\in[k_-,k_+],
\label{eq:slope}
\end{equation}
with $k_+=\Omega_c/\Omega_{\min}$ and $k_-=\Omega_c/\Omega_{\max}$. Since $|\mathbf n|=1$ and $n_y>0$, the height and $n_x$ fix the state. At a given height on the rising branch, the history of the drive enters the state through $n_x$ alone, the spin stored along the drive axis. Below the equator the slope is positive, and a weaker drive stores more spin along the drive axis per unit rise. Up to the first turning point of the spin, integration from the south pole gives
\begin{equation}
k_-\sin^2\theta\le n_x\le k_+\sin^2\theta,\qquad \theta\le\frac{\pi}{2},
\label{eq:boundS}
\end{equation}
and the constant drives at $\Omega_{\max}$ and $\Omega_{\min}$ attain the two bounds. With Eq.~(\ref{eq:speedphi}) the angular speed obeys
\begin{equation}
\Omega_{\min}(1-k_+^2\sin^2\theta)^{1/2}\le\dot\theta\le\Omega_{\max}(1-k_-^2\sin^2\theta)^{1/2}.
\label{eq:speed}
\end{equation}
The two sides are the speeds of the constant drives at $\Omega_{\min}$ and $\Omega_{\max}$ at the same angle. A weak drive slows the charging in two ways. It rotates the spin at a low rate, and it leaves the interaction more time to store spin along the drive axis. A trajectory turns where $n_y=0$, that is, where $n_x=\sin\theta$, and Eq.~(\ref{eq:boundS}) requires $\sin\theta\ge1/k_+$ there. Above the threshold, $k_+<1$, no trajectory turns below the equator, and the lower bound on the angular speed stays positive. At and below the threshold no trajectory turns before the charge reaches $q_{\rm tr}(\Omega_{\min})$, which equals one half at the threshold.

Integrating $dt=d\theta/\dot\theta$ up to the target angle gives the limits on the charging time. The upper bound on the angular speed gives the lower limit $\tau_-$, and the lower bound gives the upper limit $\tau_+$,
\begin{equation}
\tau_-=\frac{F(\bar\theta,k_-)}{\Omega_{\max}}\le\tau^*(\bar q)\le\frac{F(\bar\theta,k_+)}{\Omega_{\min}}=\tau_+ ,
\label{eq:window}
\end{equation}
for $\bar q\le1/2$ above the threshold and for $\bar q<q_{\rm tr}(\Omega_{\min})$ at and below it. Inverting $F$ gives the limits on the charge as functions of time,
\begin{equation}
q_-(t)\le Q(t),\qquad q(t)\le q_+(t),
\label{eq:main}
\end{equation}
where
\begin{equation}
\begin{aligned}
q_-(t)&=\frac12\big[1-\mathrm{cn}(\Omega_{\min}t,k_+)\big],\\
q_+(t)&=\frac12\big[1-\mathrm{cn}(\Omega_{\max}t,k_-)\big].
\end{aligned}
\label{eq:edges}
\end{equation}
We call $\tau_+$ and its inverse $q_-(t)$ the slow limit, and $\tau_-$ and its inverse $q_+(t)$ the fast limit. Above the threshold this argument gives the lower limit until $q_-(t)$ first reaches one half, and the upper limit until $q_+(t)$ first reaches one half. At and below the threshold the lower limit holds at all times, since $q_-(t)$ never exceeds $q_{\rm tr}(\Omega_{\min})$. The upper limit then holds until $q_+(t)$ first reaches $q_{\rm tr}(\Omega_{\min})$. If $Q(t)$ were below $q_-(t)$, the target $q_-(t)$ would be reached later than by the constant drive at $\Omega_{\min}$. If $q(t)$ were above $q_+(t)$, the target $q_+(t)$ would be reached earlier than by the constant drive at $\Omega_{\max}$. Both contradict Eq.~(\ref{eq:window}). The constant drives attain both limits, so the limits are tight.

The limits replace the Rabi angles $\Omega_{\min}t$ and $\Omega_{\max}t$ of independent two-level systems by Jacobi amplitudes. Since $\mathrm{am}(u,k)\le u$, each limit lies below the charge of independent two-level systems at the same amplitude, and the upper limit lies below the Rabi limit. For weak interaction $F(\bar\theta,k)=\bar\theta+\frac{k^2}{4}\big(\bar\theta-\frac12\sin2\bar\theta\big)+O(k^4)$, and the slow limit becomes
\begin{equation}
\tau_+\simeq\frac{\bar\theta}{\Omega_{\min}}\Big[1+\frac{k_+^2}{4}\Big(1-\frac{\sin2\bar\theta}{2\bar\theta}\Big)\Big].
\label{eq:weakwindow}
\end{equation}
The fast limit $\tau_-$ follows with $\Omega_{\max}$ and $k_-$ in place of $\Omega_{\min}$ and $k_+$. The interaction delays both limits at second order in $\chi$, and at the same target the relative delay of the slow limit is larger by the factor $r^2$. Near the threshold the slow limit at half charge, $K(k_+)/\Omega_{\min}$, diverges as a logarithm, while the fast limit stays finite.

\subsection{Limits above half charge}
\label{sec:above}

Above the equator the self-field reverses. We bound $n_x$ and the angular speed from both sides, find the charge up to which every drive arrives, and find the fastest and the slowest drives.

There the slope in Eq.~(\ref{eq:slope}) changes sign. The spin now leaves the drive axis as it rises, and a weaker drive releases more spin from the drive axis per unit rise. While the spin keeps rising, integration from the equator, where $k_-\le n_x\le k_+$, gives
\begin{equation}
k_--k_+n_z^2\le n_x\le k_+-k_-n_z^2,\qquad n_z\ge0,
\label{eq:boundN}
\end{equation}
so that $|n_x|\le k_+-k_-n_z^2$. A drive that switches at the equator attains each bound, the upper one by switching from $\Omega_{\min}$ to $\Omega_{\max}$. The region allowed by Eq.~(\ref{eq:boundN}) is wider than the one between the two constant trajectories. The lower bound on $n_x$ reaches zero at $n_z=r^{-1/2}$. Above this height the angular speed is bounded from above by $\Omega_{\max}$ alone, as in the derivation of the Rabi limit. The bounds of Eq.~(\ref{eq:boundN}) still give a lower bound on the angular speed while the spin rises,
\begin{equation}
\dot\theta\ge\Omega_{\min}\Big[1-\frac{(k_+-k_-\cos^2\theta)^2}{\sin^2\theta}\Big]^{1/2},\qquad \theta\ge\frac{\pi}{2}.
\label{eq:speedN}
\end{equation}
The right-hand side vanishes at the height $z_g$ where the outer bound $n_x=k_+-k_-z_g^2$ meets the sphere, $(k_+-k_-z_g^2)^2=1-z_g^2$. This is a quadratic equation for $z_g^2$, and the product of its roots, $(k_+^2-1)/k_-^2$, is negative for $k_+<1$. Its positive root is
\begin{equation}
z_g^2=\frac{2k_+k_--1+\Delta^{1/2}}{2k_-^2},
\label{eq:zg}
\end{equation}
with $\Delta=1-4k_-(k_+-k_-)$. Since $4k_-(k_+-k_-)\le k_+^2$, one has $\Delta\ge1-k_+^2>0$ above the threshold. The difference $(k_+-k_-z^2)^2-(1-z^2)$ is negative at the equator and positive at the north pole, so $0<z_g<1$. Below $z_g$ the lower bound on the angular speed is positive and $|n_x|<\sin\theta$, so no trajectory turns. We write $z_g=-\cos\theta_g$. At $\theta_g$ the bound vanishes as $(\theta_g-\theta)^{1/2}$, and the time to reach $\theta_g$ stays finite. Every admissible drive thus reaches the charge $q_g=(1+z_g)/2$ within the time
\begin{align}
\tilde\tau_+(q_g)&=\frac{K(k_+)}{\Omega_{\min}}\nonumber\\
&\quad+\frac{1}{\Omega_{\min}}\int_{\pi/2}^{\theta_g}\frac{\sin\theta\,d\theta}{\big[\sin^2\theta-(k_+-k_-\cos^2\theta)^2\big]^{1/2}}.
\label{eq:taurig}
\end{align}
The same integral up to a target angle between $\pi/2$ and $\theta_g$ gives the analytic slow limit $\tilde\tau_+(\bar q)$ for every target between half charge and $q_g$. Above half charge its inverse, $\tilde q_-(t)$, is a lower limit on $Q(t)$. This analytic slow limit is not attained, since equality would need $\Omega=\Omega_{\min}$ together with the outer bound on $n_x$, which needs $\Omega=\Omega_{\max}$ above the equator.

The fastest and the slowest drives above half charge, the extremal drives, follow from an optimisation over the drive. Below $\theta_g$ no trajectory turns, so the polar angle can serve as the variable for every drive up to $q_g$. The charging time and the slope of $n_x$ are then linear in $1/\Omega$, and since the band is closed an optimal drive exists. Pontryagin's maximum principle~\cite{Pontryagin1962} gives drives that switch between $\Omega_{\min}$ and $\Omega_{\max}$, apart from singular arcs, as in time-optimal control of a single spin~\cite{BoscainMason2006,Garon2013}. The final value of $n_x$ is free, so its costate vanishes at the target and the multiplier of the charging time is nonzero. On a singular arc the spin keeps $n_y=|n_z|$. On the plane $n_y=n_z$ one has $d(n_y-n_z)/dt=n_z(\chi n_x-2\Omega)$, which vanishes for the drive $\Omega=\Omega_cn_x$, and the plane $n_y=-n_z$ gives the same drive. Above the threshold this drive lies below $\Omega_{\min}$, since $n_x\le1$, so the extremal drives take the two edge values of the band alone. Near the south pole, at the equator and at the target the switching function does not vanish, and there the fastest drive takes $\Omega_{\max}$ and the slowest drive $\Omega_{\min}$. Above the equator a switch of the fastest drive to $\Omega_{\min}$, or of the slowest drive to $\Omega_{\max}$, needs $n_y>n_z$, and the reverse switch needs $n_y<n_z$. Above the threshold $d(n_y-n_z)/dt$ is negative on this plane, so a rising spin crosses it at most once, towards $n_y<n_z$. Below the equator the same switches need $n_y<-n_z$ and the reverse switches $n_y>-n_z$, and a rising spin crosses the plane $n_y=-n_z$ at most once, towards $n_y>-n_z$. A switch away from the edge value can occur before the crossing, and the return after it. In each hemisphere an extremal drive therefore keeps its value or leaves it once and returns, so it switches at most twice below and twice above the equator.

We optimised the four switching angles in 90 bands with $\Omega_{\min}$ from $1.0001\,\Omega_c$ to $3\,\Omega_c$ and $r$ from $1.1$ to $20$. The four angles were optimised at two targets in each band for each extremal drive. Drives that switch above the equator alone were optimised at targets from $q=0.52$ to $0.999$ for the fastest drive, and between half charge and $q_g$ for the slowest drive. For each choice of the angles the charging time follows from Gauss-Legendre quadrature of $d\theta/\dot\theta$ along the arcs of constant drive. The angles start from a grid and from random values and are refined by a simplex search, and direct integration of Eq.~(\ref{eq:mf}) confirms the extremal drives. The results of this search are numerical and are limited to these bands and targets. Pontryagin's principle restricts the form of the extremal drives, and it does not prove that a constant drive is optimal. The search over the switching angles is not convex and can miss an optimum. In these bands the constant drive at $\Omega_{\max}$ is the fastest drive for every target, and a direct optimisation in the time domain, in which the spin may also turn back, gave no faster drive. It uses drives that are constant on each of 120 intervals, in five bands. The constant drive at $\Omega_{\min}$ is the slowest drive up to $q_g$, except close to the threshold, with $\Omega_{\min}$ within about six per cent of $\Omega_c$ and $r$ below about $2.4$. There the weakest drive brings the spin close to the fixed point $\mathbf n=(1,0,0)$ at half charge. By Eq.~(\ref{eq:lin}) the spin leaves this point at the rate $[\Omega(\chi-\Omega)]^{1/2}$, which is largest at $\Omega=\Omega_c$. A drive that switches to $\Omega_{\max}$ after the equator and back to $\Omega_{\min}$ close to the target holds the spin near this point for longer and arrives later. The delay grows as $\Omega_{\min}$ approaches $\Omega_c$ with $r$ close to $2$, where the strong drive tends to $\chi$ and the rate under it vanishes. For the fastest drive there is a second exception. In narrower bands, with $\Omega_{\max}$ within about two per cent of $\Omega_c$, a short window of $\Omega_{\min}$ after the equator speeds the escape from the same point. It reaches targets close to full charge earlier than the constant drive at $\Omega_{\max}$, by about one part in $10^5$. Adaptive quadrature and direct integration of Eq.~(\ref{eq:mf}), both with relative tolerance $10^{-13}$, give the same gain. Within the bands and targets of this search, and away from the threshold, Eqs.~(\ref{eq:window}) and (\ref{eq:main}) hold beyond half charge, the slow limit up to $q_g$ and the fast limit up to full charge. This extension is a numerical result. The limits up to half charge, the analytic slow limit and the charge $q_g$ are derived. Close to the threshold the analytic slow limit $\tilde\tau_+$ and the Rabi limit remain valid above half charge.

Figure~\ref{fig:limits} shows these limits for one band together with four admissible drives. Each of the four drives stays between $q_-(t)$ and $q_+(t)$ up to its first maximum. The Rabi limit lies close to $q_+(t)$, and the analytic slow limit lies close to $q_-(t)$ except near $q_g$.

\subsection{The guaranteed charge}
\label{sec:guaranteed}

\begin{figure*}[t]
\centering
\includegraphics[width=\textwidth]{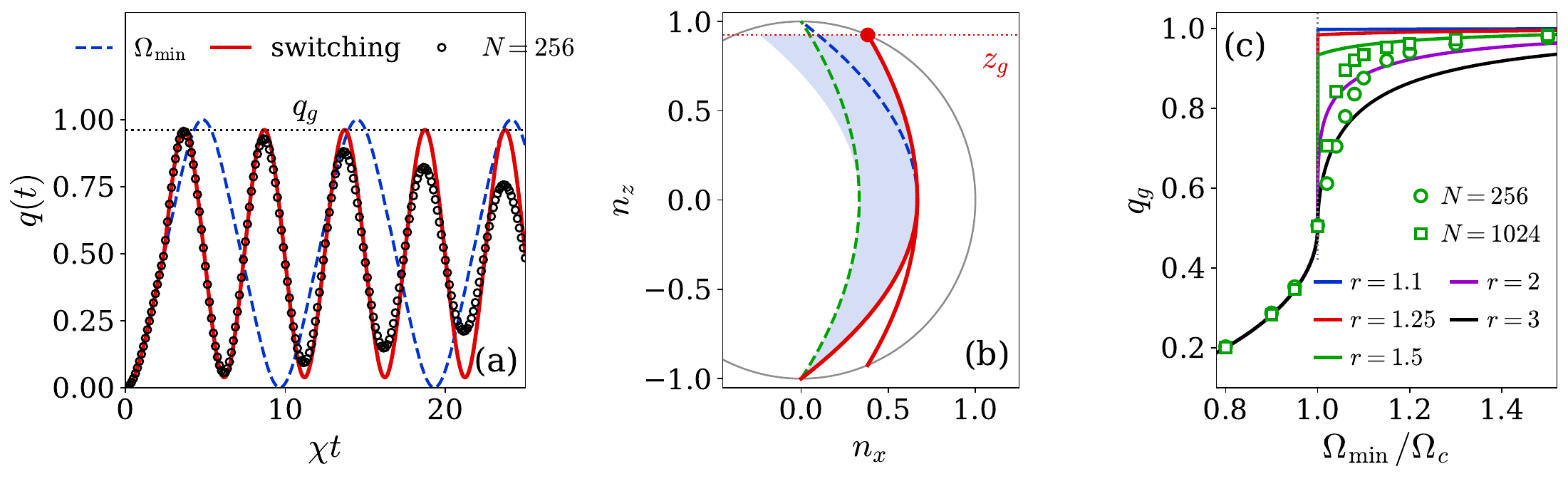}
\caption{The guaranteed charge. (a) Charge against time for $\Omega_{\min}=1.5\,\Omega_c$ and $\Omega_{\max}=3\,\Omega_c$ under the switching drive (solid line) and the constant drive at $\Omega_{\min}$ (dashed line). Circles show exact dynamics for $N=256$ under a drive that switches when the exact charge first reaches one half. The dotted line marks $q_g$. (b) Mean-field trajectories for the same band in the $(n_x,n_z)$ plane, with the grey circle marking the states with $n_y=0$. The shaded region shows the values of $n_x$ allowed by the bounds up to the height $z_g$, where the outer bound meets the sphere (dot). Dashed lines show the constant drives at $\Omega_{\min}$ (blue) and $\Omega_{\max}$ (green), and the red line the switching drive. (c) Guaranteed charge against $\Omega_{\min}/\Omega_c$ for $r=1.1$, $1.25$, $1.5$, $2$ and $3$, with the threshold marked by the dotted line. Circles ($N=256$) and squares ($N=1024$) show, for $r=1.5$, the smaller of the largest charges within $\chi t\le40$ under the constant drive at $\Omega_{\min}$ and under the switching drive. Both drives are admissible, so these points are upper bounds on the guaranteed charge of a finite battery within this time. They do not result from a minimisation over all admissible drives.}
\label{fig:guaranteed}
\end{figure*}

Above the threshold every admissible drive reaches $q_g$. We now ask whether a drive in the band can keep the charge from exceeding $q_g$.

Consider the switching drive, which holds $\Omega_{\min}$ until the charge first reaches one half, at the time $t_s$, and $\Omega_{\max}$ afterwards. Below the equator it follows the outer bound $n_x=k_+\sin^2\theta$, and the spin reaches the equator with $n_x=k_+$. For $N\to\infty$ the switch occurs at the fixed time $t_s=K(k_+)/\Omega_{\min}$, so the switching drive is an admissible function of time. After the switch the mean-field energy keeps the value $\Omega_{\max}k_+$, so the spin moves on $n_x=k_+-k_-n_z^2$, the outer bound above the equator. On this orbit
\begin{equation}
n_y^2=1-n_z^2-(k_+-k_-n_z^2)^2=k_-^2(z_g^2-n_z^2)(n_z^2+\beta^2),
\label{eq:ny}
\end{equation}
where $\beta^2=(1-2k_+k_-+\Delta^{1/2})/(2k_-^2)$ and $-\beta^2$ is the negative root of the quadratic equation for $z_g^2$. We insert $n_z=z_g\,\mathrm{cn}(w,\kappa)$, with $w$ linear in time, into $\dot n_z^2=\Omega_{\max}^2n_y^2$. With $\mathrm{sn}^2=1-\mathrm{cn}^2$ and $\mathrm{dn}^2=1-\kappa^2+\kappa^2\mathrm{cn}^2$, both sides agree for
\begin{align}
\kappa^2&=\frac{z_g^2}{z_g^2+\beta^2},\nonumber\\
\dot w^2&=\Omega_{\max}^2k_-^2(z_g^2+\beta^2)=\Omega_{\max}^2\Delta^{1/2}.
\label{eq:kappa}
\end{align}
The mean-field equations on this orbit also give $\ddot n_z=(\Omega_{\max}^2/2)\,d(n_y^2)/dn_z$. The Jacobi cosine satisfies this equation as well, which fixes the motion through the turning points. With $n_z=0$ and $\dot n_z>0$ at $t_s$, the height after the switch is
\begin{equation}
n_z(t)=z_g\,\mathrm{cn}\big(\nu(t-t_s)-K(\kappa),\kappa\big),
\label{eq:nz}
\end{equation}
with the frequency $\nu=\Omega_{\max}\Delta^{1/4}$. The charge oscillates between $(1-z_g)/2$ and $q_g$ with the period $4K(\kappa)/\nu$ and never exceeds $q_g$. No upper limit on the charging time exists for higher targets. Where the numerical search gives the constant drive at $\Omega_{\min}$ as the slowest drive, the slow limit thus jumps at $q_g$ from the arrival time of the constant drive at $\Omega_{\min}$ to infinity. Every admissible drive reaches $q_g$, and the switching drive reaches no more, so $q_g$ is the guaranteed charge of the band for $N\to\infty$,
\begin{equation}
q_g=\min_{\Omega(\cdot)}\,\sup_{t\ge0}\,q(t).
\label{eq:qgminimax}
\end{equation}
It is the largest charge that every admissible drive reaches or approaches. Its derivation rests on the bounds of Eqs.~(\ref{eq:boundS}) and (\ref{eq:boundN}) and on the closed form of the switching orbit, and it does not use the numerical optimisation of Sec.~\ref{sec:above}. Above the threshold every admissible drive reaches $q_g$ within the finite time $\tilde\tau_+(q_g)$ of Eq.~(\ref{eq:taurig}). In general the supremum over time in Eq.~(\ref{eq:qgminimax}) need not be attained at a finite time. Here the limit $N\to\infty$ is taken at each time before the supremum over time, so $q_g$ describes a large battery over the times at which mean-field dynamics holds. The switching drive keeps the charge at or below $q_g$ at all times, and this is a property of the mean-field equations. For a finite battery these equations hold over a time that grows with $N$, as $\ln N$ near the threshold~\cite{VardiAnglin2001}, and at later times its charge need not obey $q_g$. The switching drive uses the reversal of the self-field. Below the equator the weakest drive stores the most spin along the drive axis, and above it the strongest drive releases the least spin per unit rise. The spin then turns back at $z_g$ before it reaches the north pole. The guaranteed charge refers to the same drives as the threshold, resonant and controlled through the amplitude alone. With the detuning $\delta=-\chi n_z$ of Sec.~\ref{sec:mf} every drive in the band reaches full charge by the time $\pi/\Omega_{\min}$. This detuning has to follow the charge, which depends on the unknown amplitude, so it requires monitoring of the charge. A detuning with a preset time dependence leaves a part of the self-field in place.

At and below the threshold the lower speed bound of Eq.~(\ref{eq:speed}) is positive up to the angle $\theta_{\rm tr}$ with $\sin\theta_{\rm tr}=1/k_+$. It vanishes there as $(\theta_{\rm tr}-\theta)^{1/2}$ for $k_+>1$ and as $\pi/2-\theta$ for $k_+=1$. Every admissible drive therefore reaches $q_{\rm tr}(\Omega_{\min})$, or approaches it for $k_+=1$, while the constant drive at $\Omega_{\min}$ never exceeds it. The guaranteed charge at and below the threshold is $q_g=q_{\rm tr}(\Omega_{\min})$, independent of $\Omega_{\max}$. At the threshold $q_g$ equals one half, and the weakest constant drive approaches it without reaching it, since its time to the equator diverges. A finite upper limit on the charging time then exists for every target below one half, and none exists for the target one half.

At the threshold, $k_+\to1$, one has $k_-\to1/r$ and $\Delta\to(1-2k_-)^2$. For $r\ge2$ the root $z_g$ tends to zero, and $q_g$ is continuous at the threshold, where it equals one half. Above the threshold $q_g-1/2$ grows as $(\Omega_{\min}/\Omega_c-1)^{1/2}$ for $r>2$ and as $(\Omega_{\min}/\Omega_c-1)^{1/4}$ for $r=2$, with infinite slope in both cases. For $r<2$ the root tends to $z_g^2=r(2-r)$, so that
\begin{equation}
q_g\to\frac12\Big[1+\sqrt{r(2-r)}\,\Big],\qquad k_+\to1 ,
\label{eq:jump}
\end{equation}
and $q_g$ jumps at the threshold. We call a band with $r<2$ narrow. The jump follows from the stability of the fixed point $\mathbf n=(1,0,0)$. Just above the threshold the spin again reaches half charge close to this point. For $r>2$ the strongest drive exceeds $\chi$, the point is stable by Eq.~(\ref{eq:lin}), and the spin stays near the equator. For $r<2$ the point remains unstable under the strongest drive, and the spin leaves it along an orbit that reaches a high charge.

For a wide band, $k_-\to0$, the root tends to $z_g^2=1-k_+^2$, and
\begin{equation}
q_g\to\frac12\Big[1+\Big(1-\frac{\Omega_c^2}{\Omega_{\min}^2}\Big)^{1/2}\Big],\qquad \Omega_{\max}\to\infty .
\label{eq:wide}
\end{equation}
An unbounded drive after the switch freezes the spin stored along the drive axis at $n_x=k_+$. The spin then circles the $x$ axis, and its height cannot exceed $(1-k_+^2)^{1/2}$. For weak interaction at fixed $r$, expansion of $\Delta^{1/2}$ to second order in $k_-(k_+-k_-)$ gives $z_g^2=1-(k_+-k_-)^2+O(k_+^4)$ and
\begin{equation}
1-q_g\simeq\frac{\chi^2}{16}\Big(\frac{1}{\Omega_{\min}}-\frac{1}{\Omega_{\max}}\Big)^2 .
\label{eq:weak}
\end{equation}
The deficit $1-q_g$ is of second order in the interaction and vanishes for a band of zero width. For $r$ close to one the main effect of the interaction is then the threshold itself, near which the window of charging times widens.

Figure~\ref{fig:guaranteed} shows the switching dynamics and the region allowed by the bounds on $n_x$. It also shows the guaranteed charge against $\Omega_{\min}/\Omega_c$, with the self-trapped branch below the threshold and the jump for narrow bands.

\section{Finite batteries and collective decay}
\label{sec:finite}

\begin{figure*}[t]
\centering
\includegraphics[width=\textwidth]{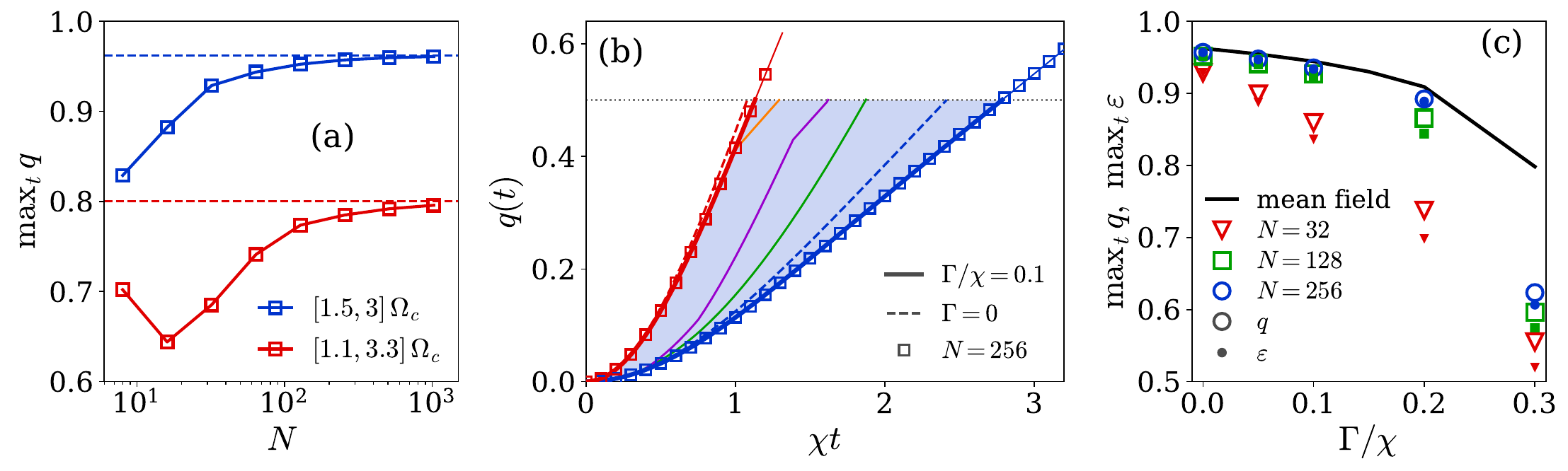}
\caption{Finite batteries and collective decay. (a) Smaller of the largest charges within $\chi t\le40$ under the constant drive at $\Omega_{\min}$ and under the switching drive, against $N$ for the bands $[1.5,3]\,\Omega_c$ and $[1.1,3.3]\,\Omega_c$. Dashed lines show the mean-field $q_g$. The points compare two admissible drives and not all of them, so they are upper bounds on the guaranteed charge of a finite battery within this time. (b) Limits below half charge for the band $[1.5,3]\,\Omega_c$ and the collective decay rate $\Gamma=0.1\,\chi$. Thick lines show the decaying constant drives at $\Omega_{\min}$ (blue) and $\Omega_{\max}$ (red) up to half charge, and thin lines of the same colour continue them. Dashed lines show the same drives without decay, and the shaded region lies between the two decaying limits. Green, orange and purple lines show three admissible drives with decay. These are a linear ramp from $\Omega_{\min}$ to $\Omega_{\max}$ over $0\le\chi t\le3$, a random telegraph signal between the two edges with mean dwell time $1/\chi$, and a drive with random values in the band and mean dwell time $0.3/\chi$. Squares show exact dynamics of the two decaying constant drives for $N=256$, and the dotted line marks half charge. (c) Largest charge within $\chi t\le40$ for the band $[1.5,3]\,\Omega_c$ against $\Gamma/\chi$. The line shows the switching drive in mean field, where it gives the smaller value, and open symbols the smaller value under the two drives in exact dynamics for $N=32$, $128$ and $256$. Filled symbols show the largest ergotropy per two-level system in units of $\omega_0$ for $\chi\ll\omega_0$, again the smaller value under the two drives. As in (a), the symbols are upper bounds within this time and not minima over all admissible drives.}
\label{fig:finite}
\end{figure*}

The limits and the guaranteed charge of Sec.~\ref{sec:limits} hold for $N\to\infty$, while the Rabi limit holds for any $N$. This section compares the mean-field results with exact dynamics of finite batteries and then adds collective decay. We write $[1.5,3]\,\Omega_c$ for the band with $\Omega_{\min}=1.5\,\Omega_c$ and $\Omega_{\max}=3\,\Omega_c$, and in the same way for other bands.

In a finite battery, quantum fluctuations spread the state around the mean-field orbit. Exact dynamics for $N=256$ follows the switching orbit during the first oscillations and stays below $q_g$, as Fig.~\ref{fig:guaranteed}(a) shows. The spread lowers the later maxima. Figure~\ref{fig:finite}(a) shows the smaller of the largest charges under the constant drive at $\Omega_{\min}$ and under the switching drive. In exact dynamics the switching drive switches when the charge first reaches one half. The initial state fixes this time, so the drive is a function of time. Where the exact charge stays below one half, the switching drive is the constant drive at $\Omega_{\min}$. For small $N$ the constant drive holds the charge lower, and for large $N$ the switching drive does. The largest charge approaches the mean-field $q_g$ as $N$ grows. Since both drives are admissible, the guaranteed charge of a finite battery within the same time cannot exceed this charge. The points are not minima over all admissible drives, so they are not values of a finite-size counterpart of Eq.~(\ref{eq:qgminimax}). For the band $[1.5,3]\,\Omega_c$ the deviation is of order $1/N$, as expected from the relative weight $1/N$ of the covariances. The approach is slower for the band $[1.1,3.3]\,\Omega_c$, whose lower edge lies nearer the threshold. Under the constant drive at $\Omega_{\min}$ the spin then passes near the fixed point $\mathbf n=(1,0,0)$, which is unstable for this drive. Just above the threshold the approach is slowest, as the exact points in Fig.~\ref{fig:guaranteed}(c) show for $r=1.5$. In a finite battery the jump of $q_g$ is smoothed over a range of amplitudes above the threshold, and for $r=1.5$ this range narrows close to $N^{-1/2}$ between $N=64$ and $N=1024$. Below the threshold the exact points follow the trapped charge. At the threshold they lie above the mean-field value of one half, so $q_g$ is not a bound on the charge of a finite battery.

Energy conservation after the switch also restricts the charge of a finite battery. After the switch at $t_s$ the drive is constant, and $\langle\hat H\rangle=(\chi/N)\langle\hat J_z^2\rangle+\Omega_{\max}\langle\hat J_x\rangle$ is conserved. Since $\langle\hat J_z^2\rangle\le J^2$ and $\chi/(N\Omega_{\max})=k_-/J$, this gives
\begin{equation}
\langle\hat J_x\rangle_t\ge\langle\hat J_x\rangle_{t_s}-\frac{k_-}{J}\big(J^2-\langle\hat J_z^2\rangle_{t_s}\big)\equiv cJ
\label{eq:finiteN}
\end{equation}
for $t\ge t_s$. For $c>0$ the length of the mean spin gives $\langle\hat J_z\rangle\le J(1-c^2)^{1/2}$, and the charge cannot exceed $[1+(1-c^2)^{1/2}]/2$ at any time after the switch. For $N\to\infty$ one has $c=k_+-k_-$, and the spin stored along the drive axis keeps the battery away from full charge. This value lies above $q_g$. For $N\to\infty$ the orbit after the switch has $n_x\ge k_+-k_-$, so $z_g^2\le1-(k_+-k_-)^2$. Unlike $q_g$, this bound holds for every $N$ and at all times after the switch. The exact results for finite $N$ cover the window $\chi t\le40$, which contains about seven periods of the mean-field switching orbit for the band $[1.5,3]\,\Omega_c$. For the two bands of Fig.~\ref{fig:finite}(a) the charge under the switching drive stays below $q_g$ within this window for every $N$ shown. At later times Eq.~(\ref{eq:finiteN}) is the bound that holds for a finite battery.

We now add collective decay into an environment at zero temperature,
\begin{equation}
\dot{\hat\rho}=-i\big[\hat H,\hat\rho\big]+\frac{\gamma}{2}\big(2\hat J_-\hat\rho\hat J_+-\hat J_+\hat J_-\hat\rho-\hat\rho\hat J_+\hat J_-\big),
\label{eq:lindblad}
\end{equation}
with $\hat J_\pm=\hat J_x\pm i\hat J_y$, the density matrix $\hat\rho$ and the decay rate $\gamma$ of a single two-level system. This master equation describes superradiant emission~\cite{Dicke1954,GrossHaroche1982}, and with a twisting term it gives the dissipative Lipkin-Meshkov-Glick model~\cite{MorrisonParkins2008}. It assumes a Markovian environment with a flat spectral density near $\omega_0$ and $\Omega,\chi\ll\omega_0$~\cite{Breuer2002}. Collective emission has the linewidth $N\gamma$, so the condition on the decay is $N\gamma\ll\omega_0$, with a spectral density that is flat over this width. The master equation neglects local decay and dephasing of the two-level systems, which take the state out of the symmetric sector and shorten the collective spin. It also assumes that all two-level systems couple in the same way to the radiation field, as in a lossy cavity, or in a sample small compared with the wavelength when dipole-dipole shifts are negligible~\cite{GrossHaroche1982}. The coherent part of the same coupling is proportional to $\hat J_+\hat J_-=\hat{\mathbf J}^2-\hat J_z^2+\hat J_z$ and renormalises $\omega_0$ and $\chi$. Both parts of the coupling keep their form in the rotating frame, since the phases of $\hat J_-$ and $\hat J_+$ cancel. The symmetry between $\chi$ and $-\chi$ of Sec.~\ref{sec:model} survives, since the antiunitary map reverses both $\hat J_\pm$. The dissipator adds $-\gamma\langle\hat J_+\hat J_-\rangle\le0$ to $d\langle\hat J_z\rangle/dt$. It never adds to the rate of charging, so the inequality in Eq.~(\ref{eq:rate}) and the Rabi limit still hold. The dissipator also adds $(\gamma/2)\langle\hat J_+\hat J_z+\hat J_z\hat J_-\rangle$ to $d\langle\hat J_x\rangle/dt$ and $(i\gamma/2)\langle\hat J_z\hat J_--\hat J_+\hat J_z\rangle$ to $d\langle\hat J_y\rangle/dt$. Factorising the products with $\langle\hat J_\pm\rangle=J(n_x\pm in_y)$ gives
\begin{equation}
\dot{\mathbf n}=\mathbf B\times\mathbf n-\Gamma(\mathbf e_z-n_z\mathbf n),\qquad \Gamma=\frac{\gamma N}{2},
\label{eq:mfdecay}
\end{equation}
where $\mathbf e_z$ is the unit vector along $z$ and $\Gamma$ is the collective decay rate. The limit $N\to\infty$ is taken at fixed $\Gamma$, so the rate $\gamma=2\Gamma/N$ of a single two-level system falls as $1/N$, in the same way as the interaction enters Eq.~(\ref{eq:H0}) through $\chi/N$. With time in units of $1/\chi$, Eq.~(\ref{eq:mfdecay}) contains the parameters through the ratios $\Omega/\chi$ and $\Gamma/\chi$ alone. For emission into a lossy cavity of a given linewidth, $\gamma$ is proportional to the inverse of the mode volume, so $\Gamma$ does not depend on $N$ at a fixed density of the two-level systems. The condition on the linewidth reads $\Gamma\ll\omega_0$. The decay pulls the spin along the sphere towards the south pole. The height falls at the rate $\Gamma(1-n_z^2)$, largest at the equator, as in a superradiant burst. At fixed $\gamma$ the rate $\Gamma$ grows in proportion to $N$. Since $|n_y|\le\sin\theta$, the $z$ component of Eq.~(\ref{eq:mfdecay}) gives $\dot n_z\le\sin\theta\,(\Omega-\Gamma\sin\theta)$. For $\Gamma>\Omega_{\max}$ the spin therefore stays below the equator, at $\sin\theta\le\Omega_{\max}/\Gamma$, under every drive in the band, and the charge of a large battery tends to zero as $N$ grows. With decay the state is mixed. The right-hand side of Eq.~(\ref{eq:erg}) then gives the energy above the ground state, and the ergotropy can be lower. We consider cyclic unitary operations on the collective spin, which keep the state in the symmetric sector. Cyclic unitary operations on the full space of the two-level systems can also leave this sector. They form a larger set, and the largest work they can extract lies between this ergotropy and the energy above the ground state. Let $\lambda_0\ge\lambda_1\ge\dots\ge\lambda_N$ be the eigenvalues of $\hat\rho$ in the symmetric sector. The passive state places $\lambda_j$ on the level $m=-J+j$~\cite{Allahverdyan2004}. It has the charge $q_p=\sum_j\lambda_j\,j/N$ and the variance $\mathrm{Var}_p(\hat J_z)$, and the ergotropy per two-level system in units of $\omega_0$ is
\begin{align}
\varepsilon&=q-q_p+\frac{\chi}{\omega_0}\big[q(q-1)-q_p(q_p-1)\big] \nonumber\\
&\quad{}+\frac{\chi}{\omega_0}\,\frac{\mathrm{Var}(\hat J_z)-\mathrm{Var}_p(\hat J_z)}{N^2}.
\label{eq:ergmixed}
\end{align}
For a pure state $q_p$ and $\mathrm{Var}_p(\hat J_z)$ vanish, and Eq.~(\ref{eq:erg}) follows. For $\chi\ll\omega_0$ the ergotropy reduces to $q-q_p$. With decay, $q$ measures the population of the excited level, and the limits of this section are limits on this population. The stored work is $\varepsilon$.

Decay also moves the threshold. For a constant drive the dissipator changes the mean-field energy at the rate
\begin{equation}
\dot h=\Gamma n_z\big[\Omega n_x-\chi(1-n_z^2)\big].
\label{eq:hdot}
\end{equation}
On the orbit at the threshold, $n_x=1-n_z^2$, this rate equals $-(\chi\Gamma/2)n_z(1-n_z^2)$, which is positive below the equator. Decay pulls the spin back towards the south pole, where the interaction energy is larger. The drive term has to take up this energy by storing more spin along the drive axis. On the threshold orbit $dt=d\theta/(\Omega_c\cos\theta)$, so decay raises $h$ from the south pole to the equator by $\Gamma\int_0^{\pi/2}\sin^2\theta\,d\theta=\pi\Gamma/4$. At the equator $h=\Omega n_x$ cannot exceed $\Omega$. To first order in $\Gamma$ the spin then crosses the equator when the drive exceeds the shifted threshold
\begin{equation}
\Omega_\Gamma=\Omega_c+\frac{\pi}{4}\,\Gamma .
\label{eq:shift}
\end{equation}
At $\Gamma=0.3\,\chi$ direct integration of Eq.~(\ref{eq:mfdecay}) gives the threshold $1.476\,\Omega_c$, within one per cent of Eq.~(\ref{eq:shift}).

We now extend the limits below half charge to decay. In the angles of Sec.~\ref{sec:mf} the decay does not turn the transverse spin, and it lowers the angular speed,
\begin{equation}
\dot\theta=\Omega\cos\varphi-\Gamma\sin\theta .
\label{eq:thetadecay}
\end{equation}
Below the equator the slope of Eq.~(\ref{eq:slope}) becomes
\begin{equation}
\frac{dn_x}{dn_z}=\frac{n_z(\Gamma n_x-\chi n_y)}{\Omega n_y-\Gamma\sin^2\theta},
\label{eq:slopedecay}
\end{equation}
which decreases with $\Omega$ while the spin rises and $\chi n_y>\Gamma n_x$. A weaker drive then stores more spin along the drive axis per unit rise, as without decay. The angular speed of Eq.~(\ref{eq:thetadecay}) grows with $\Omega$ and falls with $n_x$. Below the equator $n_x\ge0$ for every drive, since $\dot n_x=\chi|n_z|n_y>0$ where $n_x=0$. The condition $\chi n_y>\Gamma n_x$ holds on the rising branch of every decaying constant drive. Where $n_x=2k\sin^2\theta$, Eq.~(\ref{eq:slopedecay}) gives the slope $-2kn_z$, half the slope of the curve $2k\sin^2\theta$. Near the south pole $n_x\simeq k\sin^2\theta$ lies below this curve, and with the smaller slope a rising trajectory cannot cross it, so it keeps $n_x<2k\sin^2\theta$. With $\Omega n_y>\Gamma\sin^2\theta$ this gives $\chi n_y>2k\Gamma\sin^2\theta>\Gamma n_x$. A comparison with the two decaying constant trajectories needs this condition at the points where a trajectory touches one of them. Up to half charge the decaying constant drives at $\Omega_{\min}$ and $\Omega_{\max}$ therefore remain the slowest and the fastest drives, provided the decaying constant drive at $\Omega_{\min}$ rises up to the equator. To first order in $\Gamma$, Eq.~(\ref{eq:slopedecay}) with $\theta$ as the variable gives on a constant drive
\begin{align}
n_x&=k\sin^2\theta+\frac{\Gamma k}{\Omega}\,I(\theta),\nonumber\\
I(\theta)&=\frac{\arcsin(k\sin\theta)-k\sin\theta\,(1-k^2\sin^2\theta)^{1/2}}{2k^3}.
\label{eq:nxdecay}
\end{align}
The second term is the extra spin that decay stores along the drive axis. Inserting it into Eq.~(\ref{eq:thetadecay}) and expanding $dt=d\theta/\dot\theta$ to first order in $\Gamma$ shows that the decay delays the arrival of a constant drive at the target angle $\bar\theta$ by $\Gamma D(\bar\theta)$, with
\begin{align}
D(\bar\theta)&=\frac{1}{\Omega^2}\int_0^{\bar\theta}\bigg[\frac{\sin\theta}{1-k^2\sin^2\theta}\nonumber\\
&\qquad+\frac{k^2I(\theta)}{(1-k^2\sin^2\theta)^{3/2}}\bigg]d\theta.\label{eq:delay}
\end{align}
Without interaction $D=(1-\cos\bar\theta)/\Omega^2$, and at half charge the delay is the fraction $2\Gamma/(\pi\Omega)$ of the charging time. The interaction enlarges the delay, and near the threshold the first-order delay of the slow limit diverges. At half charge $\Omega^2(1-k^2)D$ tends to $\pi/4$ as $k\to1$. Equation~(\ref{eq:thalf}) gives the same delay when the threshold rises by $\pi\Gamma/4$.

Figure~\ref{fig:finite}(b) shows the limits with decay for the band $[1.5,3]\,\Omega_c$ and $\Gamma=0.1\,\chi$, together with three admissible drives and exact dynamics for $N=256$. The exact dynamics follows from Eq.~(\ref{eq:lindblad}) in the symmetric sector, propagated with the action of the matrix exponential. Decay delays both limits, and each of the three drives stays between them up to half charge. Figure~\ref{fig:finite}(c) shows that decay lowers the largest charge. The largest ergotropy falls with it. Both are reached near the first maximum of the charge, where the ergotropy lies below the charge by the charge $q_p$ of the passive state. At this time the mixed state has its weight on a small number of eigenvectors, although its purity is low. The passive state then holds fewer than five excitations in all cases of Fig.~\ref{fig:finite}(c), and $q_p$ becomes smaller as $N$ grows. The loss of the largest charge by decay is therefore a loss of the largest extractable work of almost the same size. At later times the drive and the decay spread the state over many eigenvectors, and the ergotropy falls further below the charge, the more so the smaller the battery. For the band $[1.5,3]\,\Omega_c$ the shifted threshold $\Omega_\Gamma$ approaches $\Omega_{\min}$ at the largest decay rate of Fig.~\ref{fig:finite}(c). In mean-field dynamics the constant drive at $\Omega_{\min}$ then passes the equator at a low speed, and in a finite battery its largest charge stays far below full charge. For the band $[1.1,3.3]\,\Omega_c$, Eq.~(\ref{eq:shift}) puts $\Omega_\Gamma$ above $\Omega_{\min}$ already for $\Gamma>0.064\,\chi$, and the constant drive at $\Omega_{\min}$ then traps the battery below half charge.

Table~\ref{tab:summary} collects the results with their ranges and the way each is obtained.

\begin{table*}[t]
\caption{Results on the charging of the battery under a drive in the band $[\Omega_{\min},\Omega_{\max}]$. Mean field denotes $N\to\infty$ at fixed time, taken before the supremum over time in $q_g$, and numerical the optimisation of Sec.~\ref{sec:above}, for the bands and targets given there.}
\label{tab:summary}
\begin{ruledtabular}
\begin{tabular}{llp{7.8cm}l}
Result & Equation & Range & Basis \\
\hline
Rabi limit & (\ref{eq:exact}) & $t\le\pi/\Omega_{\max}$, any $N$, also with decay & Derivation \\
Two-sided limits $\tau_\pm$, $q_\pm(t)$ & (\ref{eq:window}) to (\ref{eq:edges}) & $\bar q\le1/2$ above the threshold, $\bar q<q_{\rm tr}(\Omega_{\min})$ at and below & Derivation, mean field \\
Same limits above half charge & (\ref{eq:window}) to (\ref{eq:edges}) & Slow limit up to $q_g$, fast limit up to full charge, away from the threshold, in the bands examined & Numerical, mean field \\
Analytic slow limit $\tilde\tau_+$ & (\ref{eq:taurig}) & From half charge to $q_g$ & Derivation, mean field \\
Guaranteed charge $q_g$ & (\ref{eq:zg}), (\ref{eq:qgminimax}) & Above the threshold, $q_{\rm tr}(\Omega_{\min})$ at and below & Derivation, mean field \\
Charge after the switch & (\ref{eq:finiteN}) & After the switch, any $N$ & Derivation \\
Shifted threshold $\Omega_\Gamma$ & (\ref{eq:shift}) & First order in $\Gamma$ & Derivation, mean field \\
Limits with decay & (\ref{eq:slopedecay}) & Up to half charge, while the decaying drive at $\Omega_{\min}$ passes the equator & Derivation, mean field \\
Delay by decay $\Gamma D$ & (\ref{eq:delay}) & First order in $\Gamma$ & Derivation, mean field \\
Largest ergotropy with decay & (\ref{eq:ergmixed}) & $N=32$, $128$, $256$, $\chi t\le40$, $\chi\ll\omega_0$ & Exact dynamics \\
\end{tabular}
\end{ruledtabular}
\end{table*}

\section{Conclusion}
\label{sec:conclusion}

We have derived two-sided speed limits for a collective-spin quantum battery with a one-axis-twisting interaction, charged by a resonant drive whose amplitude is known within a band. The interaction alone cannot change the number of excitations, and the collective spin has a bounded length. With the interaction the battery therefore charges no faster than under a Rabi rotation at the largest amplitude, for any size of the battery and also with collective decay. In a large battery the charge sets a self-field that adds to the drive. Below half charge this self-field stores part of the transverse spin along the drive axis. This slows the charging and, for a drive weaker than a threshold, traps the battery below half charge. Near the threshold the time to half charge diverges as a logarithm. For a drive that changes within the band, the angular speed of the spin lies between the speeds of the weakest and the strongest constant drives until half charge. This gives tight lower and upper limits on the charge as functions of time. Above the threshold, Pontryagin's principle allows the fastest and the slowest drives at most two switches below and two above half charge. Away from the threshold a numerical optimisation over a range of bands shows that the constant drives remain the fastest and the slowest drives. For this result we have numerical evidence and no proof. An upper limit on the charging time exists up to a guaranteed charge. The guaranteed charge is derived and does not rely on the optimisation. It is a result for a large battery, with the limit of large size taken before that of long times. Close to the threshold a drive that switches twice reaches charges near the guaranteed charge later than the weakest constant drive. When the strongest drive tends to the interaction strength, this delay grows as the weakest drive approaches the threshold. A drive that switches once at half charge reaches no more than the guaranteed charge, and its dynamics has a closed form. For narrow bands the transition between Josephson and Rabi dynamics makes the guaranteed charge jump at the threshold. For weak interaction the guaranteed charge falls short of full charge by an amount of second order in the interaction strength. In a finite battery the jump is smoothed, and the exact dynamics comes closer to the mean-field results as the number of two-level systems grows. This comparison covers a finite window of time and two drives of the band. Collective decay shifts the self-trapping threshold upwards. While the weakest drive still carries the spin past the equator, the decaying constant drives remain the slowest and the fastest drives below half charge. Decay delays them at first order in its rate. With decay the charge measures the population of the excited level. In the finite batteries examined the largest ergotropy falls together with the largest charge and stays below it by a few excitations. Without decay, keeping a charge once reached requires switching the drive off, which calls for monitoring of the charge or for feedback. The self-trapping threshold and the guaranteed charge are limits of control through the amplitude of a resonant drive. A detuning that follows the charge cancels the self-field and removes both limits, at the cost of monitoring the charge. Phase noise and an uncontrolled detuning add rotations about other axes, which change the geometry of the bounds. Two-component Bose-Einstein condensates, in which self-trapping has been observed, offer a direct test of the limits without decay. Atoms in an optical cavity offer a test with collective decay.

\begin{acknowledgments}
This work was supported in part by the National Key Research and Development Program of China under Contract No.~2025YFA1613900, and by the National Natural Science Foundation of China (NSFC) under Grants No.~12475087 and No.~12235008. During the preparation of this work the authors used Claude Opus 5.5 and Claude Fable 5.2 (Anthropic) in order to check the code and the language of the manuscript. After using these tools, the authors reviewed and edited the content as needed and take full responsibility for the content of the published article.
\end{acknowledgments}

\section*{Data availability}
The data that support the findings of this article are not publicly available. The data are available from the authors upon reasonable request.

\bibliography{refs}

\end{document}